\documentclass[reprint,amsmath,amssymb,pra,aps,superscriptaddress]{revtex4-2}

\usepackage{amsmath}
\usepackage{amssymb}
\usepackage{graphicx}
\usepackage{xcolor}
\usepackage{booktabs}
\usepackage{multirow}
\usepackage{natbib}
\usepackage{lipsum}
\usepackage{algorithm}
\usepackage{algpseudocode}
\makeatletter
\edef\ftype@algorithm{\the\c@float@type}
\makeatother
\usepackage[english]{babel}
\usepackage{hyperref}

\usepackage[normalem]{ulem}

\hypersetup{
    colorlinks=true,
    linkcolor=blue,
    citecolor=blue,
    urlcolor=blue
}

\begin{document}
\title{Calibrating Rydberg atom quantum simulator from many-body dynamics using diffusion transformer}
\affiliation{School of Physics and Astronomy and Centre for the Mathematics and Theoretical Physics of Quantum Non-equilibrium Systems, University of Nottingham, Nottingham NG7 2RD, United Kingdom}
\affiliation{National Gravitation Laboratory, MOE Key Laboratory of Fundamental Physical Quantities Measurement, and School of Physics, Huazhong University of Science and Technology, Wuhan, Hubei 430074, People's Republic of China}
\affiliation{Shanghai Zhongqi Wuliang Quantum Technology Co. Ltd., Shanghai, China}

\author{Tianyi Yan}
\thanks{These authors contributed equally.}
\affiliation{School of Physics and Astronomy and Centre for the Mathematics and Theoretical Physics of Quantum Non-equilibrium Systems, University of Nottingham, Nottingham NG7 2RD, United Kingdom}
\affiliation{Shanghai Zhongqi Wuliang Quantum Technology Co. Ltd., Shanghai, China}

\author{Feng-Yuan Kuang}
\thanks{These authors contributed equally.}
\affiliation{National Gravitation Laboratory, MOE Key Laboratory of Fundamental Physical Quantities Measurement, and School of Physics, Huazhong University of Science and Technology, Wuhan, Hubei 430074, People's Republic of China}

\author{Weibin Li}
\affiliation{School of Physics and Astronomy and Centre for the Mathematics and Theoretical Physics of Quantum Non-equilibrium Systems, University of Nottingham, Nottingham NG7 2RD, United Kingdom}

\begin{abstract}
The interatomic distances of a programmable Rydberg atom array fix the interaction strength in its many-body Hamiltonian, yet verifying them by imaging becomes increasingly demanding as array size grows. Here we show that the geometry of a one-dimensional Rydberg atom chain can instead be read out from the many-body dynamics that the geometry itself generates. A conditional diffusion transformer (DiT) infers all nearest-neighbor bond lengths from site-resolved occupation time series following a quench from the all-ground state $|\mathbf{0}\rangle$, assuming the known form of the Hamiltonian. Here the interaction strength $C_6$ is never supplied, even though the training set spans more than two orders of magnitude in $C_6$. A model trained on chains of $L=3$--$7$ sites recovers bond lengths for displacements as small as $0.5\,\mu$m ($\approx6\%$ of the nominal lattice spacing), including configurations with multiple simultaneous defects. For single-defect tests, the median absolute errors over distorted bonds at $L=5,6,7$ are $0.059$, $0.069$, and $0.066\,\mu\mathrm{m}$ at weak interactions, and $0.058$, $0.301$, and $0.050\,\mu\mathrm{m}$ at intermediate interactions, respectively. Temporal rotary positional embeddings (RoPE) and spatial attention with linear biases (ALiBi) allow inference at $L=8$--$11$ without retraining; at weak interactions, the same single-defect error measure increases from $0.069\,\mu\mathrm{m}$ at $L=8$ to $0.152\,\mu\mathrm{m}$ at $L=11$.  We show that the blockade-subspace leakage is crucial and distortion-dependent at weak and intermediate $C_6$, where recovery is good, but strongly suppressed under strong blockade, where kinetically constrained dynamics become insensitive to bond length. Hence the success and failure of the inference are set by how much geometric information the dynamics retain. Our results identify the dynamical window between strong blockade and interaction free regime, in which a neutral-atom array can be used to calibrate its own geometry.
\end{abstract}

\maketitle

\section{Introduction}

Programmable arrays of individually trapped Rydberg atoms are a standard platform for quantum simulation and quantum information~\cite{saffman_quantum_2010, labuhn_tunable_2016, bernien_probing_2017, browaeys_many-body_2020, henriet_quantum_2020, adams_rydberg_2020, morgado_quantum_2021, kaufman_quantum_2021,wuConciseReviewRydberg2021}. A global laser drives each atom from the ground state to a Rydberg state, and the Rydberg atoms interact through the van der Waals potential $V_{ij}=C_6/|\mathbf{r}_i-\mathbf{r}_j|^6$~\cite{saffman_quantum_2010, singer_long-range_2005, comparat_dipole_2010, beguin_direct_2013, sibalic_arc_2017}. The strong interaction can suppress simultaneous excitation of neighboring atoms within the blockade radius~\cite{jaksch_fast_2000, lukin_dipole_2001, urban_observation_2009, gaetan_observation_2009, wilk_entanglement_2010, barredo_demonstration_2014}. The many-body Hamiltonian of the array is therefore fixed, up to a few global parameters, by the interatomic distances, which are the classical control parameter programmed by the tweezer positions before the quench~\cite{endres_atom-by-atom_2016, barredo_atom-by-atom_2016, barredo_synthetic_2018, ebadi_quantum_2021, scholl_quantum_2021}.


\begin{figure}[thbp]
    \centering
    \includegraphics[width=1.0\linewidth]{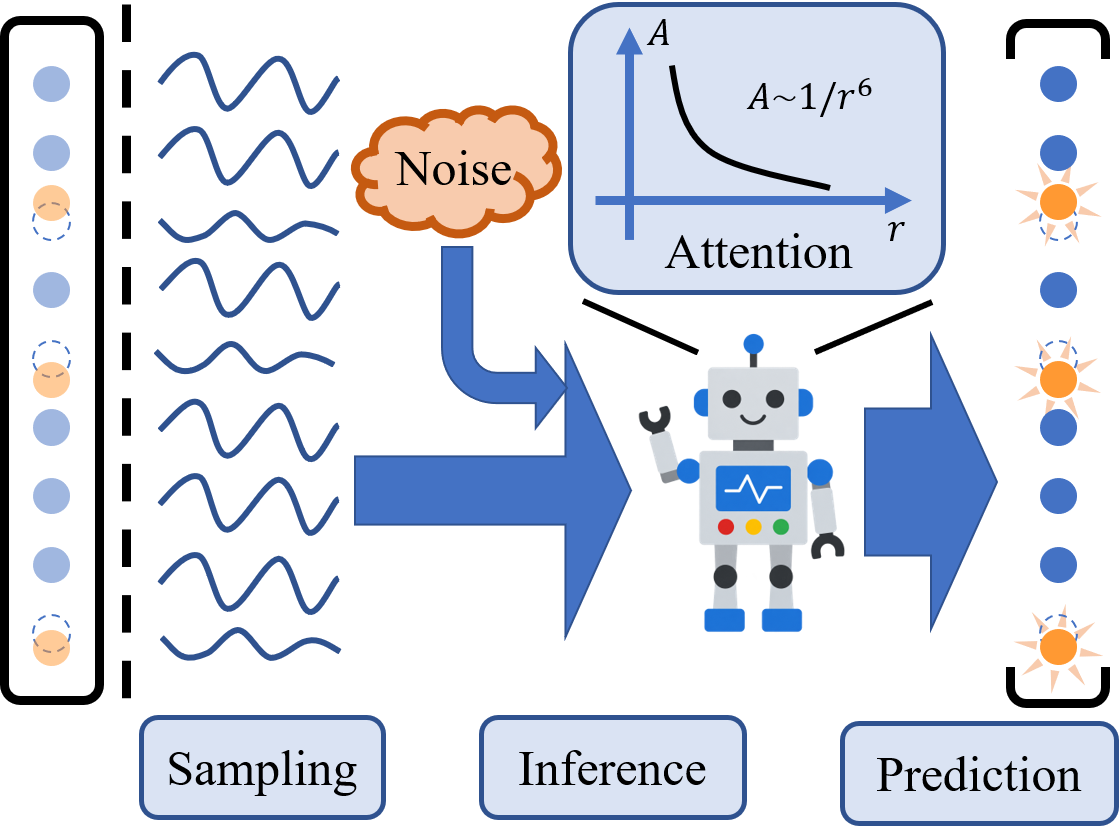}
    \caption{Schematic of the inference process. Given site-resolved Rydberg occupation dynamics, the trained DiT starts from Gaussian noise and generates estimates of the bond lengths in the underlying array. The attention inset illustrates the comparison between the spatial decay of attention and the van der Waals scaling. From the occupation dynamics, spatial defects of the atom array are identified. See text for details.}
    \label{fig:schematic-plot}
\end{figure}


The rapid growth of neutral-atom platforms, from a few hundred atoms to a 6,100-atom tweezer array with coherent control and to the continuous operation of more than 3,000 qubits~\cite{manetsch_tweezer_2025, chiu_continuous_2025}, has made the calibration of the geometry an increasingly important experimental problem. At these scales, small deviations in tweezer positions, thermally induced atomic motion, and shot-to-shot fluctuations in the realized configuration change the interatomic distances, and hence every interaction strength, of the system. Standard approaches, such as imaging the loaded array, rearranging atoms, and calibrating the optical potentials before the dynamics begins~\cite{endres_atom-by-atom_2016, barredo_atom-by-atom_2016, barredo_synthetic_2018, scholl_quantum_2021, schymik_single_2021, Chew2024Ultraprecise}, becomes increasingly demanding as arrays grow. We show that the dynamics generated by the array are an underused calibration channel. Because interactions spread the influence of a local geometric defect through the entire chain~\cite{bernien_probing_2017, Lienhard2018Observing, keesling_quantum_2019, semeghini_probing_2021, Simard2025Learning, Mukherjee2025Quantumnetwork}, the site-resolved occupation carries information about the geometry, and that information can be read out from the same data that are used for analyzing the many-body physics.

The arrays are subject to various experimental conditions that affect both the dynamics and their measurement. Thermal motion displaces atoms from their trap centers. On the microsecond timescale of the quench, these offsets can be treated as frozen; because the van der Waals interaction depends on the inverse sixth power of distance, they can alter the couplings and suppress coherent spreading~\cite{Marcuzzi2017Facilitation, de_leseleuc_accurate_2018, wurtz2023aquilaqueras256qubitneutralatom, dag_emergent_2025, werner2026quantumsimulationheisenbergxxz, wang_directional_2025}.  Experiments reduce these fluctuations by cooling the atoms and tightening the traps, and compare measurements with simulations that include fitted positional disorder~\cite{dag_emergent_2025,zhangObservationNonHermitianManybody2025a}.  Finite efficiency of the fluorescence readout introduces additional errors, as population is typically read in the low-lying sector. Unequal misclassification rates for the two states can therefore bias the measured occupations~\cite{endres_atom-by-atom_2016, bernien_probing_2017, levine_parallel_2019, de_leseleuc_observation_2019, schymik_single_2021}. Corrections to the readout include a calibrated assignment matrix, removal of one state before imaging~\cite{madjarov2020high}, and rejection of shots that violate a conserved excitation number~\cite{Kim2024Realization}.

In this work we investigate the following inverse problem. Given the Rydberg atom Hamiltonian, including a global Rabi drive $\Omega$, a detuning $\Delta$, the van der Waals interactions of unknown strength $C_6$, and the site-resolved occupation dynamics following a quench from the all ground-state $|\mathbf{0}\rangle$, recover the nearest-neighbor bond lengths $r_i=|\mathbf{r}_{i+1}-\mathbf{r}_i|$ of an $L$-site chain. The configurations contain one or more geometric defects: a tweezer displaced from its programmed site, changing one or two bonds by $0.5\,\mu$m or more at a nominal spacing of $8\,\mu$m, well above the thermal width. Two limits make this problem challenge. Under strong blockade, the evolution becomes kinetically constrained~\cite{jaksch_fast_2000, lukin_dipole_2001, urban_observation_2009, gaetan_observation_2009, wilk_entanglement_2010, barredo_demonstration_2014}, as once a bond is blockaded, further changes to its length have little effect on the occupations, and the dynamics erase precisely the information one wants to recover. In the opposite limit, a sufficiently stretched bond carries so little interaction that the two sites approach independent Rabi oscillations that depend weakly on the separation. Useful inference is therefore expected only in the intermediate regime, where interactions are strong enough to spread the influence of a defect but weak enough that the occupations still respond to the geometry.

Dynamics carries microscopic information and the trained models can extract it. For example, occupation records have been used to learn unknown couplings and to reconstruct prepared states following a quench~\cite{Zhang2014Quantum, wang_experimental_2017, Li2020HamiltonianTomography, Gluza2021Recovering, valenti_scalable_2022, gebhart_learning_2023, wilde_scalably_2026, peruzzo_reconstructing_2026}. Neural networks have recovered superconducting-qubit trajectories~\cite{flurin2020using}, characterized qubit environments~\cite{papic_neural-network-based_2022}, and reconstructed many-body states in Rydberg arrays~\cite{torlai2019integrating}. Correlation data have been used to learn interaction parameters~\cite{Simard2025Learning, Mukherjee2025Quantumnetwork}. None, however, recovers the \emph{geometry} of the array from site-resolved occupation dynamics. The geometry as a classical parameter sets the Hamiltonian itself. Hence the inference must remain useful across such unknown parameter regime.
	
We address this inverse problem with a conditional diffusion transformer (DiT)~\cite{peebles_scalable_2023}, as illustrated in Fig.~\ref{fig:schematic-plot}. The DiT takes the occupation record as its sole physical input and generates an ensemble of bond-length estimates from which we report the mean and the spread. Temporal rotary positional embeddings (RoPE)~\cite{su_roformer_2024} and spatial attention with linear biases (ALiBi)~\cite{press_train_2022} encode relative time and lattice separations, so that a model trained on chains of $L=3$--$7$ can be applied, without retraining, to longer chains. We study configurations with single and multiple displaced sites (defects), and use blockade-subspace leakage as a diagnostic of the geometric information retained in the dynamics.

Our main results are the following. (i)~Accurate bond recovery within the training lengths, including configurations with multiple simultaneous defects, in the weak- and intermediate-interaction regimes. (ii)~Extrapolation to chains $L=8$--$11$, up to $57\%$ longer than the longest training chain, with degradation as the blockade strengthens. (iii)~A physical account of the interaction dependence through blockade leakage. It is appreciable and distortion-dependent at weak and intermediate $C_6$, where recovery is good, and strongly suppressed under strong blockade. (iv)~Spatial attention in the model trained on the widest length range that decays with lattice separation with an exponent close to the van der Waals value, once the imposed ALiBi bias is accounted for.

\section{Models and Methods}
\label{sec:methods}
\subsection{Rydberg atom Hamiltonian}
For an open chain with atomic positions $\mathbf{r}_j$, a laser couples the ground state $|0\rangle$ and Rydberg state $|1\rangle$ with Rabi frequency $\Omega$.  The many-body Rydberg Hamiltonian reads ($\hbar\equiv1$)
\begin{equation}
    \label{eq:rydberg-hamiltonian}
    H = \frac{\Omega}{2}\sum_{j=1}^{L}\sigma^x_j - \Delta\sum_{j=1}^{L} n_j + \sum_{1\le i<j\le L}V_{ij}n_i n_j,
\end{equation}
where $\sigma_j^x = |0\rangle_j\langle 1| + |1\rangle_j\langle 0|$, $n_j = |1\rangle_j\langle 1|$, and $V_{ij}=C_6/|\mathbf{r}_i-\mathbf{r}_j|^6$.  We retain all pair interactions and set $\Delta=0$ in the numerical dynamics. When the interaction induced shift exceeds the Rabi frequency, Rydberg excitation of adjacent sites is suppressed, leading to the Rydberg blockade~\cite{jaksch_fast_2000, lukin_dipole_2001, urban_observation_2009, gaetan_observation_2009, wilk_entanglement_2010, barredo_demonstration_2014,shaoRydbergSuperatomsArtificial2024a}.


The nearest-neighbor blockade limit provides a useful reference. If adjacent excitations are forbidden and interactions beyond nearest neighbors are neglected, the projected dynamics are generated by~\cite{lesanovsky_many-body_2011, lesanovsky_interacting_2012}
\begin{equation}
    H_\mathrm{eff} = \frac{\Omega}{2}\sum_{j}P_{j-1}\sigma_{j}^{x}P_{j+1} - \Delta\sum_j n_j,
    \label{eq:projected-hamiltonian}
\end{equation}
where $P_j=1-n_j$ and $P_0=P_{L+1}=I$. At $\Delta=0$, Eq.~\eqref{eq:projected-hamiltonian} is the PXP Hamiltonian~\cite{turner_weak_2018, turner_quantum_2018, serbyn_quantum_2021}. This constrained model is used for the leakage diagnostic, rather than the Hamiltonian used to generate our data: finite blockade and longer-range interactions remain present in Eq.~\eqref{eq:rydberg-hamiltonian}.

\subsection{Inference task and data}
\label{sec:method-inference-task}
We consider a one-dimensional Rydberg chain with $L$ sites and infer its $L-1$ nearest-neighbor bond lengths from site-resolved occupation dynamics. The Hamiltonian form and drive parameters are assumed known, while the geometry is unknown. The input is a matrix $\mathbf{D}\in\mathbb{R}^{T\times L}$: each row contains the occupations across the chain at one of $T$ times separated by $\Delta t$. The physical target is $\mathbf{r}=(r_1,\ldots,r_{L-1})$, with $r_i=|\mathbf{r}_{i+1}-\mathbf{r}_i|$. The geometry remains fixed during the evolution.

Unless otherwise stated, the model is trained on chains of lengths $L=3$--$7$ for 100 epochs. The training data use 10 logarithmically spaced values of the van der Waals coefficient $C_6$, from $6.6\times10^4$ to $3.3\times10^7\,\mathrm{MHz}\cdot\mu\mathrm{m}^6$. The nominal spacing is $R=8\,\mu\mathrm{m}$, and the Rabi frequency is $\Omega=2.5\,\mathrm{MHz}$. All dynamics start from $|\mathbf{0}\rangle$, with every atom in its ground state.
We compute the occupation expectation values $D_{aj}=\langle\psi(t_a)|n_j|\psi(t_a)\rangle$ by exact diagonalization of the full Hamiltonian. The records contain $T=2000$ samples at $t_a=a\Delta t$, $a=0,\ldots,1999$, with $\Delta t=0.01\,\mu\mathrm{s}$, covering $0\le\Omega t\le49.975$. These are noiseless expectation values for each fixed geometry, without finite-shot sampling or readout errors. The network receives the occupation record and diffusion variables; $C_6$ is not supplied as a separate conditioning input. Because of this, the model must infer the interaction regime from the occupations themselves, even though the training set spans $C_6$ in a large range.

At nominally undistorted sites, positional offsets are drawn from a zero-mean Gaussian with standard deviation $0.02\,\mu\mathrm{m}$ to represent small thermal displacements. At a defect site, the offset is drawn from a zero-mean Gaussian with standard deviation $1\,\mu\mathrm{m}$, accepting only offsets with magnitude greater than $0.5\,\mu\mathrm{m}$. A displaced boundary site changes one bond, whereas a displaced interior site changes two. We test configurations with both single and multiple defect sites.

The conditional DiT maps the occupation record to bond estimates by iteratively denoising an initially Gaussian sample, as illustrated in Fig.~\ref{fig:schematic-plot}. For a fixed  matrix $\mathbf{D}$, we generate $K$ samples from independent initial noise realizations. The reported prediction is their mean,
\begin{equation}
    \mathbf{r}^{\mathrm{ml}}=\frac{1}{K}\sum_{k=1}^{K}\mathbf{r}^{(k)}.
\end{equation}
The standard deviation across samples measures prediction spread. Accuracy is assessed separately against the true bonds using the RMSE defined in Sec.~\ref{sec:results-indist}. The results below use $K=50$ samples and 20 denoising steps per sample, as specified in the figure captions.

\subsection{Transformer}
\label{sec:method-transformer}
Transformers use self-attention to process sequences in parallel and capture dependencies between distant tokens~\cite{vaswani_attention_2023}. Here, tokens encode the spatial and temporal structure of Rydberg occupation records. We here introduce the attention mechanism and positional encodings, then explain how they enter the conditional denoiser.

Given an embedding matrix $\mathbf{X}\in\mathbb{R}^{N_{\mathrm{tok}}\times D}$, with $N_{\mathrm{tok}}$ tokens and embedding dimension $D$, each attention head forms queries, keys, and values using learnable projections $\mathbf{W}^{(Q)},\mathbf{W}^{(K)},\mathbf{W}^{(V)}\in\mathbb{R}^{D\times d_h}$~\cite{vaswani_attention_2023,Bishop2024}:
\begin{equation}
    \mathbf{Q}=\mathbf{X}\mathbf{W}^{(Q)},\quad
    \mathbf{K}=\mathbf{X}\mathbf{W}^{(K)},\quad
    \mathbf{V}=\mathbf{X}\mathbf{W}^{(V)}.
\end{equation}
Scaled dot-product attention is
\begin{equation}
    \operatorname{Attention}(\mathbf{Q},\mathbf{K},\mathbf{V})
    =\operatorname{Softmax}\!\left(\frac{\mathbf{Q}\mathbf{K}^{T}}{\sqrt{d_h}}\right)\mathbf{V},
\end{equation}
where the softmax is applied row by row, with $\operatorname{Softmax}(\mathbf{v})_i=\exp(v_i)/\sum_j\exp(v_j)$. The attention weights therefore depend on the similarity between the query and key representations.

Multi-head attention computes $H$ such operations in parallel, each with separate projections. Writing the output of head $h$ as $\mathbf{H}_h=\operatorname{Attention}(\mathbf{Q}_h,\mathbf{K}_h,\mathbf{V}_h)$, the combined output is
\begin{equation}
    \operatorname{MultiHead}(\mathbf{X})
    =\operatorname{Concat}(\mathbf{H}_0,\ldots,\mathbf{H}_{H-1})\mathbf{W}^{(o)},
\end{equation}
where $\mathbf{W}^{(o)}\in\mathbb{R}^{Hd_h\times D}$ projects the concatenated heads back to dimension $D$. Separate heads can represent different spatial and temporal dependencies.

We embed the input using a two-dimensional convolution with kernel and stride $(4,1)$. The resulting tokens lie on a grid $(t_p,l)$, where $t_p\in\{0,\ldots,T_p-1\}$, $T_p=T/4$, and $l\in\{0,\ldots,L-1\}$; the grid is flattened in row-major order.

Temporal structure is encoded using rotary positional embeddings (RoPE) on the first half of each head~\cite{su_roformer_2024}. Let $d'=d_h/2$ and $\mathbf{y}\in\mathbb{R}^{d'}$ denote this half of a query or key at time-patch index $t_p$. RoPE pairs component $n$ with component $n+d'/2$ and applies the rotation
\begin{equation}
\begin{pmatrix} \tilde{y}_n \\ \tilde{y}_{n+d'/2} \end{pmatrix}
=
\begin{pmatrix}
    \cos(t_p\theta_n) & -\sin(t_p\theta_n) \\
    \sin(t_p\theta_n) & \cos(t_p\theta_n)
\end{pmatrix}
\begin{pmatrix} y_n \\ y_{n+d'/2} \end{pmatrix},
\label{eq:rope}
\end{equation}
where $n=0,\ldots,d'/2-1$ and $\theta_n=10000^{-2n/d'}$. The remaining $d'$ components are left unrotated. Applying the same rotations to queries and keys makes their inner products depend on the relative time-patch separation.

Spatial structure is encoded by an attention with linear biases (ALiBi) term added before the softmax:
\begin{equation}
    \mathrm{scores}_{ij}^{(\ell,h)}
    =\frac{\tilde{\mathbf{q}}_i^{(\ell,h)}\tilde{\mathbf{k}}_j^{(\ell,h)T}}{\sqrt{d_h}}
    -m_h|l_i-l_j|,\quad m_h=2^{-(h+1)}.
    \label{eq:alibi}
\end{equation}
Here, $\ell$ labels the transformer block, $h$ labels the head, and $l_i,l_j$ are the lattice indices of the query and key tokens. RoPE encodes relative temporal position, while ALiBi favors nearby sites with a bias that depends only on lattice separation. These encodings can be evaluated at chain lengths beyond the training range. Their effect on inference accuracy and spatial attention is examined in Sec.~\ref{sec:results}.

\subsection{Diffusion transformer}
\label{sec:method-diffusion-transformer}
Diffusion models generate samples by reversing a forward noising process~\cite{ho_denoising_2020}. In the diffusion equations, we express the physical target bonds in the model's training coordinates, $\mathbf{x}_0=(\mathbf{r}-\mu_b)/s_b$, using the bond mean $\mu_b$ and scale $s_b$ stored with the checkpoint. Predictions are transformed back to physical lengths before averaging and computing errors. We use $n$ for the diffusion index to distinguish it from physical time. The schedule has $N_d=1000$ steps, with $\beta_n$ increasing linearly from $10^{-4}$ to $0.02$. Its marginal distribution can be sampled as
\begin{equation}
    \mathbf{x}_n=\sqrt{\bar{\alpha}_n}\,\mathbf{x}_0
    +\sqrt{1-\bar{\alpha}_n}\,\boldsymbol{\epsilon},
    \quad \boldsymbol{\epsilon}\sim\mathcal{N}(\mathbf{0},\mathbf{I}),
    \label{eq:forward-noise}
\end{equation}
where $\bar{\alpha}_n=\prod_{s=1}^{n}(1-\beta_s)$ and $0<\beta_n<1$.
For the model trained on $L=3$--$7$, the stored normalization parameters are $\mu_b=8.00038\,\mu\mathrm{m}$ and $s_b=1.25553\,\mu\mathrm{m}$.

The denoiser $\boldsymbol{\epsilon}_{\boldsymbol{\theta}}(\mathbf{x}_n,\mathbf{D},n)$ is conditioned on the noisy bond vector, the occupation dynamics, and the diffusion index. It is trained to predict the added noise by minimizing the mean squared error
\begin{equation}
    \mathcal{L}(\boldsymbol{\theta})
    =\operatorname{MSE}\!\left(\boldsymbol{\epsilon},
    \boldsymbol{\epsilon}_{\boldsymbol{\theta}}(\mathbf{x}_n,\mathbf{D},n)\right).
\end{equation}
The loss is averaged uniformly over physical bonds in each batch, excluding padding, with no diffusion-step or defect weighting. Training uses AdamW with initial learning rate $3\times10^{-4}$, cosine decay over 100 epochs, and gradient-norm clipping at 1.

For inference, we use deterministic denoising diffusion implicit model (DDIM) sampling~\cite{song_denoising_2022}. Starting from $\mathbf{x}_{N_d}\sim\mathcal{N}(\mathbf{0},\mathbf{I})$, we estimate the clean bonds as
\begin{equation}
    \hat{\mathbf{x}}_0
    =\frac{\mathbf{x}_n-\sqrt{1-\bar{\alpha}_n}\,
    \boldsymbol{\epsilon}_{\boldsymbol{\theta}}(\mathbf{x}_n,\mathbf{D},n)}{\sqrt{\bar{\alpha}_n}}.
\end{equation}
The update to an earlier diffusion index $n'<n$ is
\begin{equation}
    \mathbf{x}_{n'}=\sqrt{\bar{\alpha}_{n'}}\,\hat{\mathbf{x}}_0
    +\sqrt{1-\bar{\alpha}_{n'}}\,
    \boldsymbol{\epsilon}_{\boldsymbol{\theta}}(\mathbf{x}_n,\mathbf{D},n),
\end{equation}
with $\bar{\alpha}_0=1$ defining the clean endpoint. Our implementation uses 20 updates between integer indices spaced from $N_d$ to $1$, corresponding to stored indices 999 to 0, and returns the final iterate. Thus the numerical endpoint retains the small residual noise of the first schedule entry, $\bar{\alpha}_1=1-10^{-4}$. Sampling is reproducible for a fixed initial noise realization; different initial realizations produce the ensemble described in Sec.~\ref{sec:method-inference-task}.

We use a DiT architecture as the conditional denoiser~\cite{peebles_scalable_2023}. The noisy bond vector has length $L-1$ and is zero-padded to length $L$, then repeated along the physical-time axis. Stacking this field with $\mathbf{D}$ gives two input channels on a $T\times L$ grid. A convolutional patch embedding with kernel and stride $(4,1)$ maps four consecutive times at each site to one token, yielding $T_pL=(T/4)L$ tokens.

The diffusion index enters each block through adaptive layer normalization (adaLN)~\cite{peebles_scalable_2023}. A condition embedding $\mathbf{c}\in\mathbb{R}^{D}$ is projected to six modulation vectors:
\begin{equation}
    \mathbf{m}=\mathbf{c}\mathbf{W}_{\mathrm{mod}}+\mathbf{b}_{\mathrm{mod}},
\end{equation}
where $\mathbf{W}_{\mathrm{mod}}\in\mathbb{R}^{D\times6D}$ and $\mathbf{b}_{\mathrm{mod}}\in\mathbb{R}^{6D}$. Splitting $\mathbf{m}$ gives
\begin{equation}
    (\boldsymbol{\gamma}_1,\boldsymbol{\beta}_1,\boldsymbol{\alpha}_1,
    \boldsymbol{\gamma}_2,\boldsymbol{\beta}_2,\boldsymbol{\alpha}_2).
\end{equation}
For a token representation $\mathbf{z}$, each sublayer applies
\begin{align}
    \mathbf{z}'&=\operatorname{LayerNorm}(\mathbf{z})\odot(1+\boldsymbol{\gamma}_i)+\boldsymbol{\beta}_i,\\
    \mathbf{z}&\leftarrow\mathbf{z}+\boldsymbol{\alpha}_i\odot\mathcal{A}_i(\mathbf{z}'),
\end{align}
where $\mathcal{A}_1$ is multi-head attention, $\mathcal{A}_2$ is a multilayer perceptron, and $\odot$ denotes elementwise multiplication. Pseudocode for training and sampling appears in Appendixes~\ref{sec:appendix-dit-training-procedures} and~\ref{sec:appendix-dit-sampling}.

\subsection{Attention-distance analysis}

\label{sec:attention-distance}
The attention figures use the eight-block, eight-head model with embedding dimension 256. We evaluate a forward pass at stored diffusion index 500 ($n=501$ in the one-based diffusion notation), supplying a Gaussian bond field with variance $1-\bar{\alpha}_{501}$ and the observed occupation record. Block and head indices in the figures run from 0 to 7. Thus the attention plots describe this fixed denoising condition, rather than an average over the entire sampling trajectory.
To characterize spatial attention, we extract the attention weights at each block and head during a forward pass. For tokens $i=(t_i,l_i)$ and $j=(t_j,l_j)$, the post-softmax weights are $A_{ij}^{(\ell,h)}=\operatorname{Softmax}(\mathrm{scores}^{(\ell,h)})_{ij}$, using Eq.~\eqref{eq:alibi}. Each head has dimension $d_h=32$. We average over both physical-time indices to obtain
\begin{equation}
    \bar{A}_{l_i,l_j}^{(\ell,h)}
    =\frac{1}{T_p^2}\sum_{t_i=0}^{T_p-1}\sum_{t_j=0}^{T_p-1}
    A_{(t_i,l_i),(t_j,l_j)}^{(\ell,h)}.
    \label{eq:attention-time-integrate-out}
\end{equation}
For each fixed combination of $L$, number of defect sites $n_{\mathrm{defc}}$, and $C_6$, we then average over $M=20$ trajectories:
\begin{equation}
    \langle\bar{A}_{l_i,l_j}^{(\ell,h)}\rangle
    =\frac{1}{M}\sum_{m=1}^{M}\bar{A}_{l_i,l_j}^{(\ell,h),m}.
    \label{eq:attention-time-integrate-out-trajectory-average}
\end{equation}
Finally, averaging the two diagonals at lattice separation $r$ gives
\begin{equation}
    \begin{split}
    \langle\bar{A}^{(\ell,h)}\rangle(r)
    =\frac{1}{2(L-r)}\sum_{s=0}^{L-1-r}\Bigl[
    &\langle\bar{A}_{s,s+r}^{(\ell,h)}\rangle\\
    +{}&\langle\bar{A}_{s+r,s}^{(\ell,h)}\rangle\Bigr],
    \end{split}
    \label{eq:attention-reduced}
\end{equation}
where $r=1,\ldots,L-1$. We fit $\langle\bar{A}^{(\ell,h)}\rangle(r)\propto r^{-\alpha}$ on a log-log scale. Here, $r$ is a dimensionless lattice separation, distinct from the physical bond lengths $r_i$. The main-text analysis retains ALiBi in the attention scores; the appendixes also show the effect of removing this term from the same trained model during evaluation.

\subsection{Blockade-subspace leakage}
For each distortion at site $k$, we sample the displacement $u_k$ from $\mathcal{N}(0,~(1~\mu m)^2)$, accepting only $|u_k|>0.5~\mu m$, while the other sites receive thermal displacements from $\mathcal{N}(0, (0.02~\mu m)^2)$. We divide the accepted distortion magnitudes into 20 equal-probability intervals $[d_{m-1}, d_m)$ where $m=1,\dots,20$. We denote by $E_{k,m}$ the ensemble of realizations with a distortion at site $k$ and $|u_k|\in [d_{m-1},d_m)$, and by $N_{k,m}=|E_{k,m}|$ its size. Each ensemble contains 100 disorder realizations at a fixed site $k$.

Starting from the polarized state $|\mathbf{0}\rangle$, we evolve each realization under the full Rydberg Hamiltonian. The projector onto configurations with no adjacent Rydberg excitations is $P_{B}=\prod_{i=1}^{L-1}(I-n_in_{i+1})$. We define the blockade leakage by
\begin{equation}
    \ell_{\alpha}(t) = 1-\langle\psi_{\alpha}(t)|P_{B}|\psi_{\alpha}(t)\rangle, 
\end{equation}
which is the probability of at least one adjacent excited pair; $\alpha$ denotes a disorder configuration in $E_{k,m}$. For each ensemble, the mean leakage is
\begin{equation}
    \label{eq:mean-leakage}
    \langle\ell(t)\rangle_{k,m} = \frac{1}{N_{k,m}}\sum_{\alpha\in E_{k,m}} \ell_{\alpha}(t).
\end{equation}
We reuse each ensemble across the three distinct interaction strengths and retain the full time dependence, without temporal averaging.

To quantify the deviation from the ideal spacing across geometries, we consider $\sigma_{b}^2$ in the form,
\begin{equation}
    \sigma_b^2=\frac{1}{N_{k,m}(L-1)}\sum_{\alpha\in E_{k,m}}\sum_{i=1}^{L-1}\bigl(r_i^{(\alpha)}-R\bigr)^2,
\end{equation}
where $r_i^{(\alpha)}$ denotes the length of bond $i$ in disorder realization $\alpha$. In our numerical computations, leakage curves are ensemble means of 100 geometries, with no pointwise uncertainty bands.

\section{Results}
\label{sec:results}
The key result is that a model trained on short chains recovers bond distortions of $0.5\,\mu$m or larger in the weak- and intermediate-interaction regimes, and remains useful up to $L=11$. This identifies the dynamical window in which the geometry is readable. In the following discussion, We use the model trained on $L=3$--$7$ and the parameters specified in Sec.~\ref{sec:method-inference-task} throughout.

\subsection{In-distribution inference}
\label{sec:results-indist}
\begin{figure*}[!t]
    \centering
    \includegraphics[width=1\linewidth]{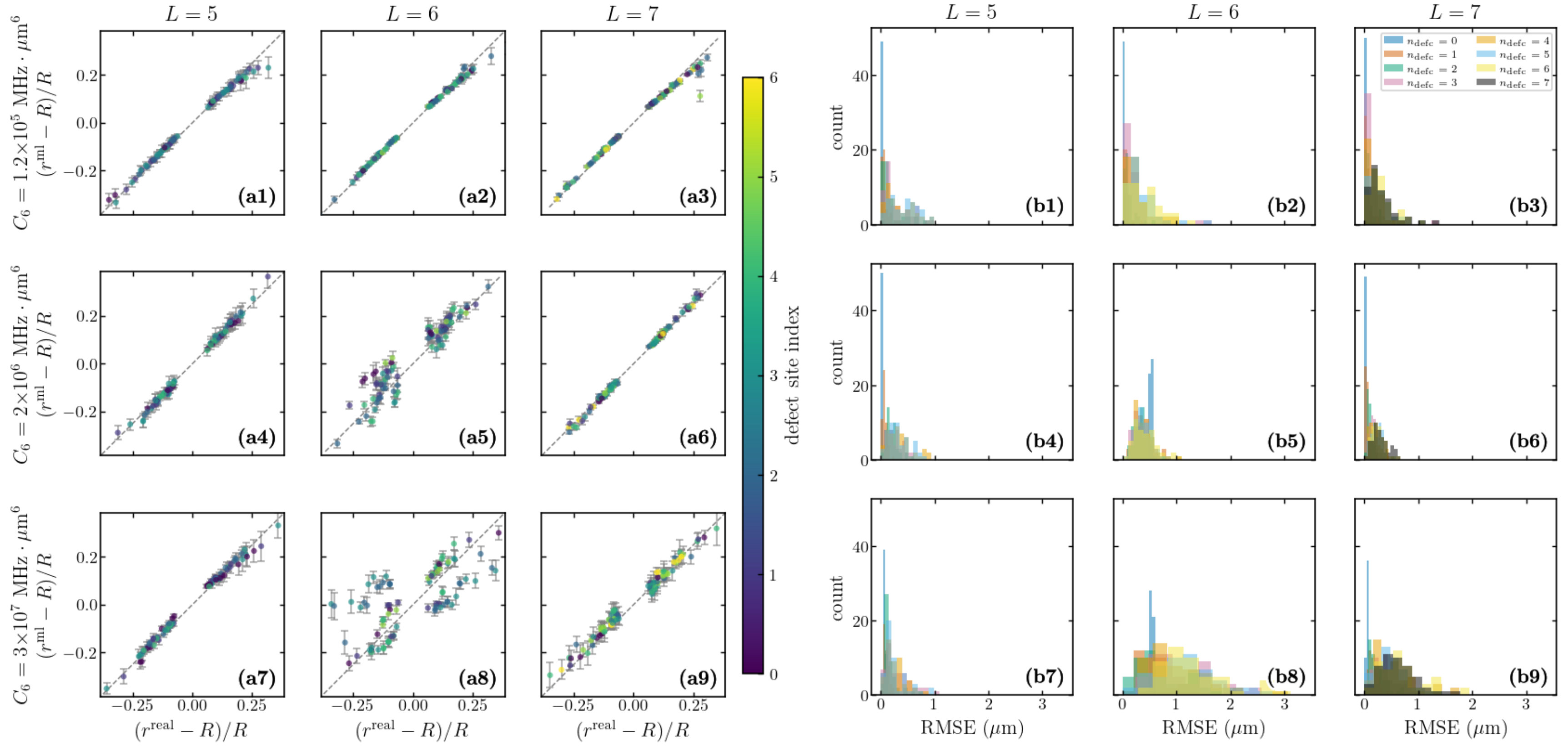}
    \caption{In-distribution bond inference after 100 training epochs on $L=3$--$7$. Columns show $L=5,6,7$; rows show $C_6=1.2\times10^5$, $2\times10^6$, and $3\times10^7\,\mathrm{MHz}\,\mu\mathrm{m}^6$ from top to bottom. These $C_6$ values are absent from the training set. (a1--a9) Predicted versus true relative bond deviations for a single defect site. Each point represents a distorted bond adjacent to the displaced atom, with all such bonds shown from 50 simulated trajectories per panel. The prediction $r^{\mathrm{ml}}$ is the mean of 50 denoising samples, each generated in 20 steps; error bars show their standard deviation. Color denotes the defect-site index. A boundary defect changes one bond, whereas an interior defect changes two. The dashed diagonal indicates perfect agreement. (b1--b9) Distributions of the per-trajectory RMSE [Eq.~\eqref{eq:rmse}] for different numbers of defect sites $n_{\mathrm{defc}}$, with 50 trajectories per value. In all panels, $\Omega=2.5\,\mathrm{MHz}$ and $R=8\,\mu\mathrm{m}$.}
    \label{fig:indist-inference}
\end{figure*}

We first evaluate bond recovery for single and multiple defect sites on chains of lengths $L=5$--$7$, which lie within the training range. The test values of $C_6$ differ from those used in training. Fig.~\ref{fig:indist-inference}(a) compares predicted and true relative bond deviations for a single defect site in the weak-, medium-, and strong-blockade regimes. Points along the diagonal indicate accurate recovery, and their colors identify the defect site. Despite training on chains that include $L=6$, the model performs poorly at this length under medium and strong blockade [Fig.~\ref{fig:indist-inference}(a5) and (a8)]. We return to the interaction dependence of the inference performance in Sec.~\ref{sec:results-leakage}.

Recovery is more robust for the tested odd chain lengths, $L=5$ and $7$, where the mean predictions generally follow the diagonal. The sample spread tends to increase for large positive bond deviations. As a bond is stretched, its interaction weakens and the corresponding dynamics approach independent Rabi oscillations, reducing their sensitivity to the precise separation.
To quantify the scatter plots, we compute the absolute bond error $e_i=|r_i^{\mathrm{ml}}-r_i^{\mathrm{real}}|$ for every plotted distorted bond and report the median separately for each $(L,C_6)$ panel. Each panel includes all such bonds from its 50 single-defect trajectories. At $C_6=1.2\times10^5\,\mathrm{MHz}\cdot\mu\mathrm{m}^6$, the medians for $L=5,6,7$ are $0.059$, $0.069$, and $0.066\,\mu\mathrm{m}$ [panels (a1)--(a3)]. At $C_6=2\times10^6\,\mathrm{MHz}\cdot\mu\mathrm{m}^6$, they are $0.058$, $0.301$, and $0.050\,\mu\mathrm{m}$ [panels (a4)--(a6)]; at $C_6=3\times10^7\,\mathrm{MHz}\cdot\mu\mathrm{m}^6$, they are $0.080$, $0.566$, and $0.133\,\mu\mathrm{m}$ [panels (a7)--(a9)].

To evaluate configurations with multiple defect sites, we compute the root-mean-square error (RMSE) between the predicted bond vector $\mathbf{r}^{\mathrm{ml}}$ and the true vector $\mathbf{r}^{\mathrm{real}}$:
\begin{equation}
    \label{eq:rmse}
    \mathrm{RMSE}= \sqrt{\frac{1}{L-1}\sum_{i=1}^{L-1}\left(r_i^{\mathrm{ml}} - r_i^{\mathrm{real}}\right)^2}.
\end{equation}
Fig.~\ref{fig:indist-inference}(b) shows RMSE distributions for different numbers of defect sites, $n_{\mathrm{defc}}$, at the same $C_6$ values as in Fig.~\ref{fig:indist-inference}(a). For $L=5$ and $7$, the RMSE distributions remain concentrated at low values across the tested $C_6$ regimes, including configurations with several defects. The observed difficulty at $L=6$ in single-site defects cases [Fig.~\ref{fig:indist-inference}(a2), (a5) and (a8)] persists under medium and strong blockade: the distributions shift toward larger errors and become broader, particularly in the strong-blockade case [Fig.~\ref{fig:indist-inference}(b8)]. These results motivate testing whether recovery also extends beyond the training lengths.

As a multi-defect-count example, the $n_{\mathrm{defc}}=2$ histograms in Fig.~\ref{fig:indist-inference}(b) have median per-trajectory RMSEs of $0.110$, $0.077$, and $0.059\,\mu\mathrm{m}$ at $L=5,6,7$ under weak interactions, and $0.172$, $0.354$, and $0.090\,\mu\mathrm{m}$ under intermediate interactions, respectively. Each median is calculated separately from the 50 trajectories in the specified histogram; each trajectory's RMSE includes all its physical bonds.

\subsection{Out-of-distribution inference}
\label{sec:results-outdist}
\begin{figure*}[!t]
    \centering
    \includegraphics[width=1\linewidth]{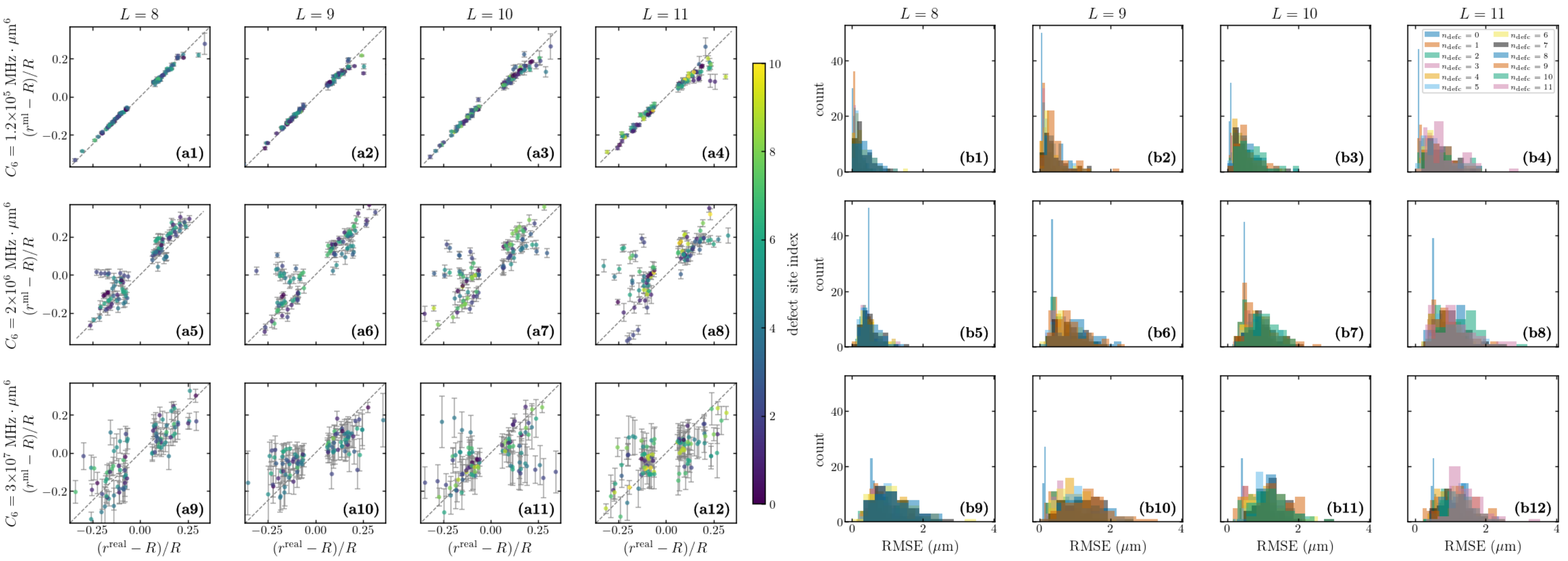}
    \caption{Out-of-distribution bond inference after 100 training epochs on $L=3$--$7$, evaluated at $L=8$--,$11$. Columns show $L=8,9,10$, and $11$; rows show $C_6=1.2\times10^5$, $2\times10^6$, and $3\times10^7\,\mathrm{MHz}\,\mu\mathrm{m}^6$ from top to bottom. These $C_6$ values are absent from the training set. (a1--a12) Predicted versus true relative bond deviations for a single defect site. Each point represents a distorted bond adjacent to the displaced atom, with all such bonds shown from 50 simulated trajectories per panel. Predictions are means of 50 denoising samples, each generated in 20 steps; error bars show their standard deviation. Color denotes the defect-site index. A boundary defect changes one bond, whereas an interior defect changes two. The dashed diagonal indicates perfect agreement. (b1--b12) Distributions of the per-trajectory RMSE [Eq.~\eqref{eq:rmse}] for different numbers of defect sites $n_{\mathrm{defc}}$, with 50 trajectories per value. In all panels, $\Omega=2.5\,\mathrm{MHz}$ and $R=8\,\mu\mathrm{m}$.}
    \label{fig:outdist-inference}
\end{figure*}

The spatial ALiBi encoding allows the trained model to process longer chains without changing its positional representation [Sec.~\ref{sec:method-transformer}]. We test whether this architectural flexibility supports accurate inference by applying the model trained on $L=3$--$7$ to chains of lengths $L=8$--$11$.

Fig.~\ref{fig:outdist-inference}(a) shows single-defect recovery in the same interaction regimes as Sec.~\ref{sec:results-indist}. Recovery extends to all four tested lengths in the weak-blockade regime [Fig.~\ref{fig:outdist-inference}(a1)--(a4)]. At intermediate interactions, many predictions still track the diagonal, but the scatter increases. Strong blockade produces broader deviations and larger sample spread. It suppresses adjacent excitations and can reduce the sensitivity of the occupation dynamics to changes in individual bond lengths. This provides a physical contribution to the loss of accuracy, although the present comparison does not yet separate reduced dynamical sensitivity from limitations of model generalization (Sec.~\ref{sec:discussion-window}).


The multiple-defect results in Fig.~\ref{fig:outdist-inference}(b) follow the same pattern. In the weak-blockade regime, the RMSE distributions remain concentrated at low values even with several defect sites [Fig.~\ref{fig:outdist-inference}(b1)--(b4)]. At intermediate interactions, recovery remains useful but the distributions broaden and shift toward larger errors; the degradation is more pronounced under strong blockade. Errors also occur for $n_{\mathrm{defc}}=0$, showing that the loss of accuracy extends to nominally undistorted chains. 

For the single-defect scatter plots in Fig.~\ref{fig:outdist-inference}(a), we likewise calculate the median absolute error over all plotted distorted bonds, separately for each $(L,C_6)$ panel. Each panel includes the bonds adjacent to the displaced atom in its 50 single-defect trajectories. At $C_6=1.2\times10^5\,\mathrm{MHz}\cdot\mu\mathrm{m}^6$, the medians at $L=8,9,10,11$ are $0.069$, $0.085$, $0.113$, and $0.152\,\mu\mathrm{m}$ [panels (a1)--(a4)]. At $C_6=2\times10^6\,\mathrm{MHz}\cdot\mu\mathrm{m}^6$, they are $0.348$, $0.389$, $0.518$, and $0.561\,\mu\mathrm{m}$ [panels (a5)--(a8)]; at $C_6=3\times10^7\,\mathrm{MHz}\cdot\mu\mathrm{m}^6$, they are $0.530$, $0.589$, $0.455$, and $0.575\,\mu\mathrm{m}$ [panels (a9)--(a12)].

\subsection{Mean blockade leakage across interaction strengths}
\label{sec:results-leakage}

\begin{figure}[!t]
    \centering
    \includegraphics[width=\linewidth,height=0.65\textheight,keepaspectratio]{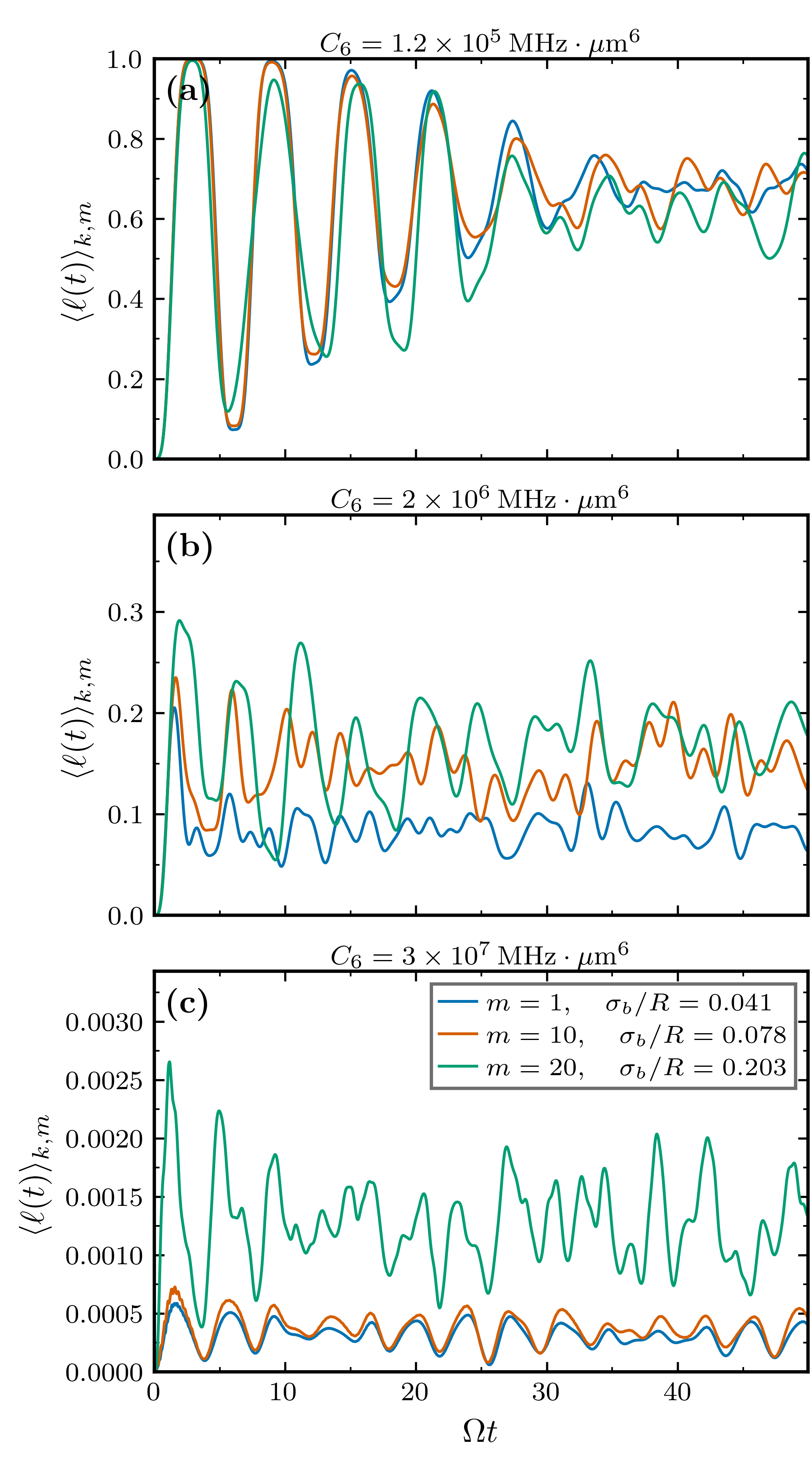}
    \caption{Ensemble-mean blockade leakage
$\langle\ell(t)\rangle_{k,m}$ for a Rydberg chain of 6 sites with a distortion at the third site across different values of $C_6$.
(a)–(c) $C_6=1.2\times10^5$, $2\times10^6$, and
$3\times10^7\,\mathrm{MHz}\cdot\mu\mathrm{m}^6$, respectively.
Blue, orange, and green curves correspond to distortion-magnitude
bins $m=1$, $10$, and $20$, with the root-mean-square bond
deviations $\sigma_b/R$ indicated in the legend.
Each curve averages 100 geometries, with the same geometries
used across all three panels. Leakage measures the probability
outside the subspace with no adjacent Rydberg excitations.
The horizontal axis shows the dimensionless time $\Omega t$.
In all panels, the chain is initialized in the all-ground state,
$R=8\,\mu\mathrm{m}$, $\Omega=2.5\,\mathrm{MHz}$, and the
detuning is zero.}
\label{fig:mean-leakage}
\end{figure}

Fig.~\ref{fig:mean-leakage} shows the mean blockade leakage for a distortion at the third site of an $L=6$ chain. Leakage is strongly oscillatory and informative at $C_6=1.2\times10^5\,\mathrm{MHz}\cdot\mu\mathrm{m}^6$, lower but still time dependent at $2\times10^6\,\mathrm{MHz}\cdot\mu\mathrm{m}^6$, and substantially suppressed at $3\times10^7\,\mathrm{MHz}\cdot\mu\mathrm{m}^6$. The curves show distortion-magnitude bins $m=1$, $10$, and $20$, with corresponding root-mean-square bond deviations $\sigma_b/R=0.041$, $0.078$, and $0.203$.

The leakage response provides a complementary view of the interaction dependence in Figs.~\ref{fig:indist-inference} and \ref{fig:outdist-inference}. For the third-site distortion shown here, leakage remains informative and varies across distortion-magnitude bins at weak and intermediate $C_6$, but is strongly suppressed at the largest $C_6$. This is consistent with the model's generally good recovery in the weak- and intermediate-interaction regimes across both the in-distribution and out-of-distribution chain lengths. The trend is not uniform: Fig.~\ref{fig:indist-inference} shows reduced accuracy at $L=6$ under medium and strong blockade, while Fig.~\ref{fig:outdist-inference} shows useful but less precise recovery at intermediate interactions and more pronounced degradation under strong blockade. At the strongest interaction, suppressed leakage accompanies poorer recovery at $L=6$ and beyond the training lengths, even though recovery at $L=5$ and $7$ remains robust. Thus, appreciable leakage can accompany dynamics that retain geometric contrast, but leakage alone does not determine inference accuracy; the chain length and the model's ability to extract information from the full occupation record also matter.
The corresponding leakage curves for the other five defect sites are shown in Appendix~\ref{sec:appendix-leakage-sites}.

\subsection{Power-law decay of lattice attention}
\label{sec:results-power-law-decay}
Here we ask whether the learned representation uses lattice separation in a way that mirrors the range of the Hamiltonian. Because ALiBi contributes a known factor $-m_h r$ to the pre-softmax scores, the informative comparison is not attention-with-ALiBi versus the physical law, but how attention with imposed bias behaves differently accross the transformer blocks.


To examine how the range of training lengths affects spatial attention, we extract the weights from each block and head and average them as described in Sec.~\ref{sec:attention-distance}. We fit their dependence on lattice separation $r=|l_i-l_j|$ to
\begin{equation}
    \label{eq:attention-scale}
    \langle \bar{A} \rangle (r) \propto \frac{1}{r^\alpha}.
\end{equation}
The van der Waals interaction decays with the sixth power of physical distance. We therefore compare the fitted exponent with $6$ as a reference, while $\alpha\approx0$ indicates nearly uniform attention. Note that attention is not itself an interaction potential, and its dependence on lattice separation need not follow the physical interaction law.

\begin{figure}[!t]
    \centering
    \includegraphics[width=1\linewidth]{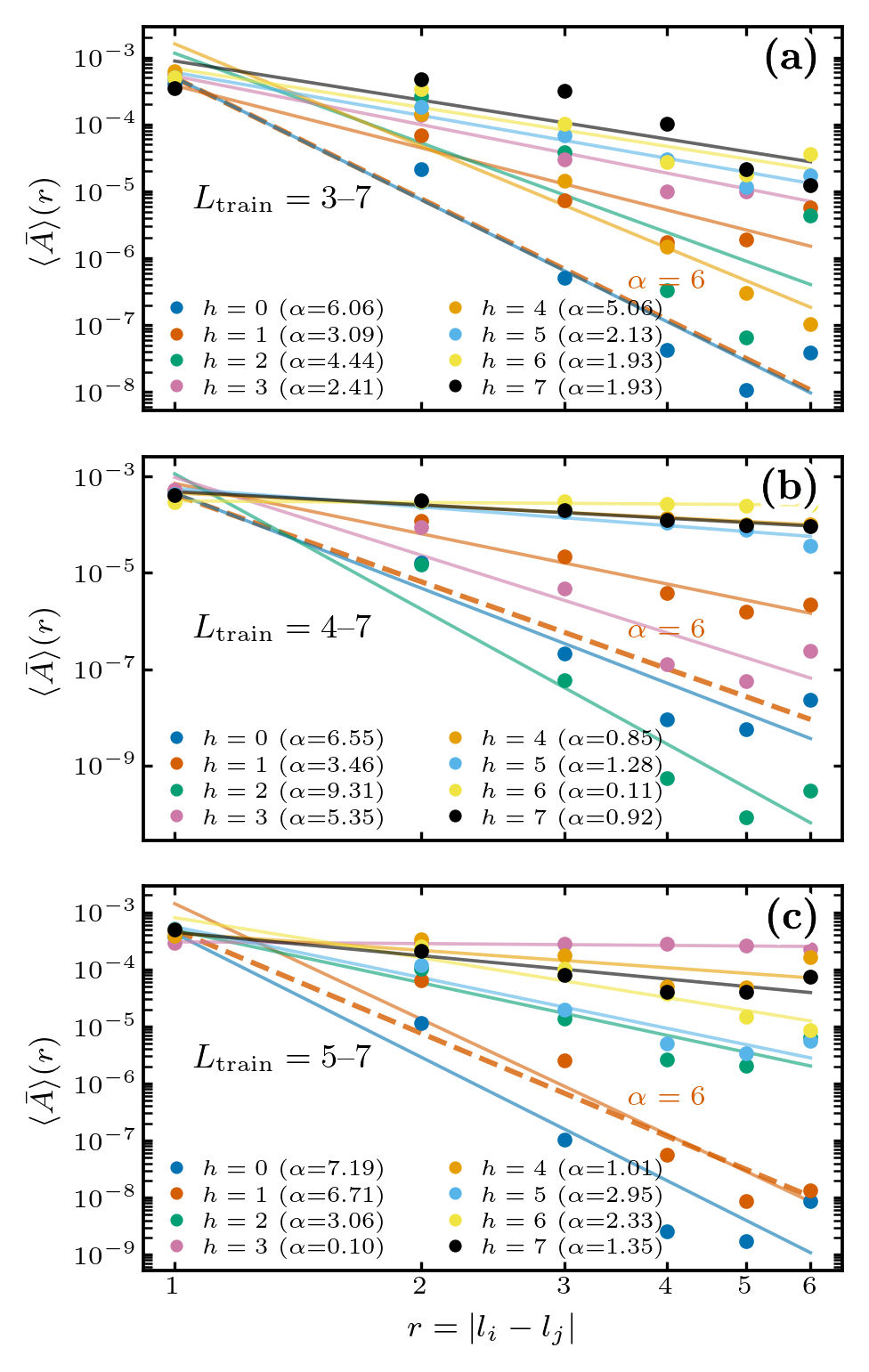}
    \caption{Averaged spatial attention $\langle\bar{A}\rangle$ versus lattice separation $r=|l_i-l_j|$ for models trained on different ranges of chain lengths. Each panel shows block 4, with colors denoting attention heads. The dashed line indicates $r^{-6}$ as a reference on the log-log axes. Attention includes ALiBi and is averaged over 20 trajectories with $L=7$ and $C_6=1.2\times10^5\,\mathrm{MHz}\,\mu\mathrm{m}^6$.}
    \label{fig:power-law-decay}
\end{figure}

Fig.~\ref{fig:power-law-decay} compares block 4 of models trained on $L=3$--$7$, $4$--$7$, and $5$--$7$. Each model uses approximately $1.26\times10^5$ examples sampled from the same underlying dataset. Some heads exhibit a pronounced decrease with distance, while others are nearly flat. The extracted weights include the ALiBi term, which already favors nearby sites. The full block- and head-resolved results, including evaluation with ALiBi omitted, are provided in Appendixes~\ref{sec:traj-averaged-attention-alibi-all-blocks-all-heads} and~\ref{sec:traj-averaged-attention-no-alibi-all-blocks-all-heads}. In block 4, head 0 of the model trained on $L=3$--$7$ gives $\alpha=6.06$, the value closest to $6$ in this comparison [Fig.~\ref{fig:power-law-decay}(a)]. The corresponding head in the models trained on $L=4$--$7$ and $5$--$7$ gives $\alpha=6.55$ and $7.19$, respectively. Most other heads have substantially smaller exponents. The exponent closest to $6$ thus occurs for the widest training range, which also gives the best weak-blockade recovery in our comparison. 

\section{Discussions}
\label{sec:discussion}

\subsection{A dynamical window for geometry inference}
\label{sec:discussion-window}
Site-resolved occupation dynamics support geometry inference within a restricted parameter window, and both edges of the window are set by physics rather than by the model. With the known Hamiltonian form but unknown $C_6$ and bonds, accurate recovery requires two things at once: the dynamics must remain sensitive to the geometry, and the model must extract that sensitivity. At fixed $R$ and $\Omega$ the data span nearest-neighbor ratios $V_{\mathrm{NN}}(r_i)/\Omega=C_6/(r_i^6\Omega)$ from much less than one to much greater than one. Under strong blockade the evolution is kinetically constrained, and an already-blockaded bond can be stretched or compressed with little effect on the occupations; in the opposite limit a stretched bond decouples into nearly independent Rabi oscillations. The increased sample spread for extended bonds and the loss of accuracy under stronger blockade (Figs.~\ref{fig:indist-inference} and~\ref{fig:outdist-inference}) are the experimental signatures of these two limits, and the distortion dependence of the leakage in Sec.~\ref{sec:results-leakage} confirms that the dynamics do retain geometric contrast between them. The present comparison attributes the failures primarily to this reduced dynamical sensitivity, although it does not yet quantify the separate contribution of model-generalization limits; the identifiability analysis sketched in Sec.~\ref{sec:results-leakage} would settle the split, as would the explicit $L=6$ diagnosis requested in Sec.~\ref{sec:results-indist}.

\subsection{Implications for experiments}
\label{sec:discussion-experiments}
As the weak-to-intermediate interaction window is accessible on current Rydberg atom array platforms, the calibration protocol is immediate applicable. With a known laser drive and detuning, one can quench the array from $|\mathbf{0}\rangle$, record the site-resolved occupations, and pass the record to the trained model. We should be careful in calibrating the Rydberg atom simulator. First, the present inference is validated on noiseless, shot-averaged records. The achievable precision in a real experiment depends on by the finite-shot and readout noise. Second, dynamical inference is complementary to imaging. The former requires no extra hardware. Instead it reuses data already measured in the experiment. Assuming that thermal offsets are frozen on the quench timescale, it probes the effective geometry experienced during the evolution, which a single pre-dynamics image does not. Third, the present model covers one-dimensional chains with known, ideal drive parameters. A realistic implementation requires re-running the Fig.~\ref{fig:indist-inference} tests with finite shot noises, as used experimentally~\cite{madjarov2020high, endres_atom-by-atom_2016}. One could evaluate the the accuracy as a function of the shot-number, which could provide the precision of the  protocol. Moreover, in higher dimensional arrays and with unknown $\Omega,\Delta$, the task becomes a different identifiability problem (potentially more difficult).

\section{Conclusion}
\label{sec:conclusion}

Calibrating a programmable quantum simulator requires knowing not only the laser fields applied to the system but the geometry in which they act. We have shown that a conditional diffusion transformer can read the nearest-neighbor geometry of a one-dimensional Rydberg atom chain out of the site-resolved occupation dynamics that the chain itself generates. A model trained on $L=3$--$7$ chains recovers single and multiple bond distortions of $0.5\,\mu$m or larger in the weak- and intermediate-interaction regimes. Because its positional encodings depend only on relative separations, our method generalizes without retraining to chains of $L=8$--$11$. The success and failure of the inference is measured by the blockade-subspace leakage, which is distortion-dependent at weak and intermediate $C_6$ but strongly suppressed under strong blockade, where kinetically constrained dynamics become insensitive to the geometry of the nearest-neighbor bonds. The dynamical window in which an array can be used to calibrate itself is therefore set by the same interplay of blockade and decoupling that governs the dynamics on the platform. In the future, finite-shot noise, readout errors, and higher-dimensional arrays remain to be examined. Extending the calibration method developed in this work along these lines would establish dynamical geometry inference as a routine tool for neutral-atom quantum technologies.

\begin{acknowledgments}
We acknowledge support from the EPSRC through Grant Nos.~EP/W015641/1 and EP/W524402/1, and the use of the University of Nottingham's Ada HPC service. TY acknowledges helpful and productive discussions with D. Niu.
\end{acknowledgments}

\section*{AI usage}
GPT-Astra assisted with manuscript revision and coding. The authors take full responsibility for the manuscript, the code, and the validity and interpretation of the results and conclusions.

\section*{Author contributions}
T.Y. designed the inference protocol, implemented the DiT and the diagnostics. T.Y. and F.-Y.K. analyzed the data, with contributions from W.L.; T.Y. and W.L. developed the physical model and the leakage analysis; all authors discussed the results and wrote the manuscript.


	

\bibliography{references}

\clearpage
\onecolumngrid
\appendix

\section{Lattice attention heatmaps with ALiBi}
\label{sec:appendix-lattice-attention-heatmaps-alibi}
\begin{figure}[htbp]
    \centering
    \includegraphics[width=0.9\linewidth]{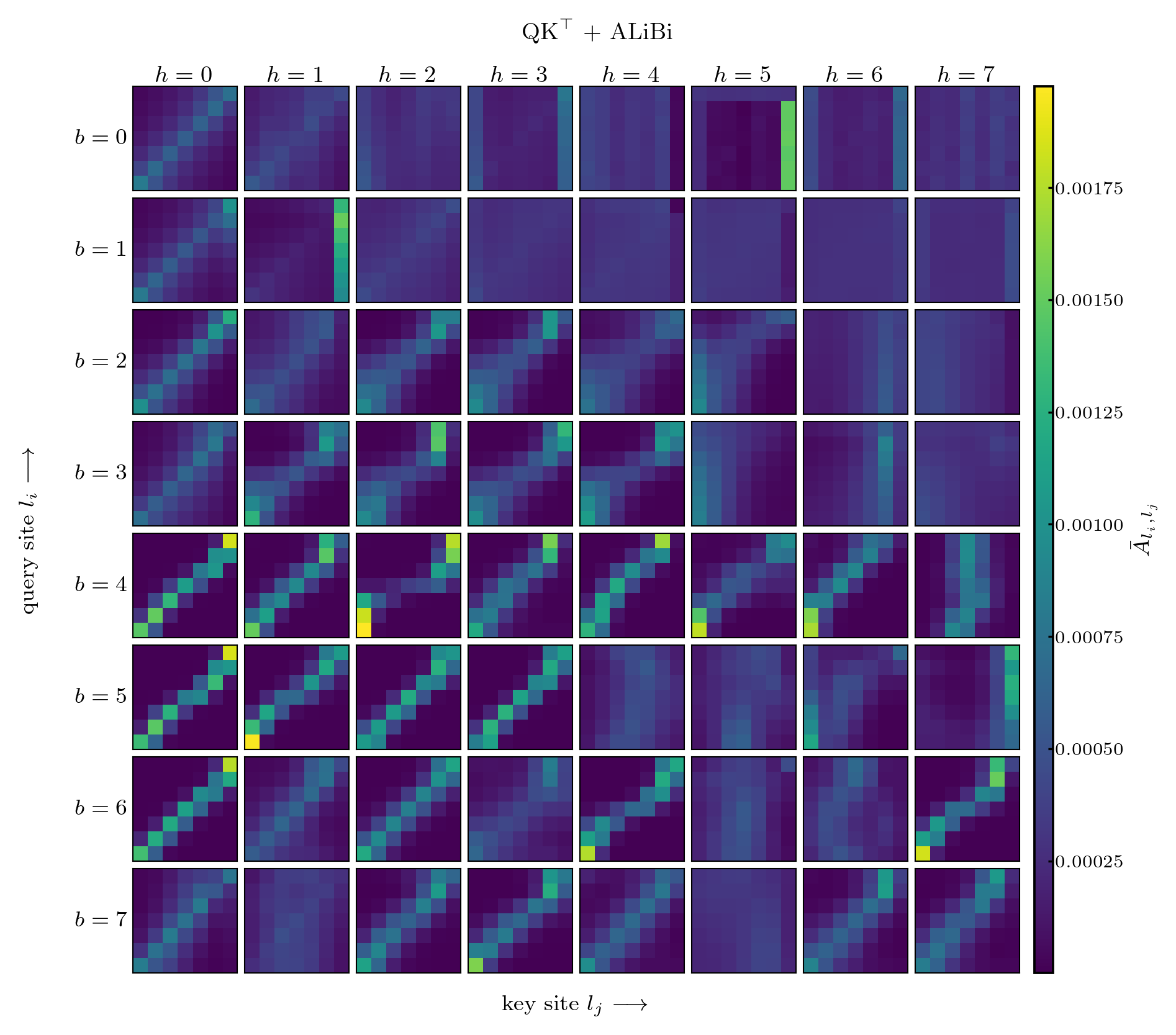}
    \caption{Spatial attention $\langle\bar{A}_{l_i,l_j}^{(\ell,h)}\rangle$ with ALiBi for all blocks and heads of the model trained on $L=3$--$7$. In each panel, the vertical axis is the query site $l_i$ and the horizontal axis is the key site $l_j$. Weights are averaged over 20 trajectories with $L=7$, one defect site, and $C_6=1.2\times10^5\,\mathrm{MHz}\,\mu\mathrm{m}^6$.}
    \label{fig:attention-heatmap-alibi}
\end{figure}

Fig.~\ref{fig:attention-heatmap-alibi} shows attention for the model trained on $L=3$--$7$, retaining the ALiBi bias in Eq.~\eqref{eq:alibi}. For each block and head, we average over physical-time indices [Eq.~\eqref{eq:attention-time-integrate-out}] and then over 20 trajectories [Eq.~\eqref{eq:attention-time-integrate-out-trajectory-average}] with $L=7$, one defect site, and $C_6=1.2\times10^5\,\mathrm{MHz}\,\mu\mathrm{m}^6$. Rows denote blocks and columns denote heads. Within each panel, the vertical axis is the query site $l_i$ and the horizontal axis is the key site $l_j$. Early blocks are nearly uniform, with weak distance dependence in some heads. More pronounced diagonal bands appear in the middle and late blocks, indicating greater attention between nearby sites. These matrices are reduced to $\langle\bar{A}\rangle(r)$ for the fits in Fig.~\ref{fig:power-law-decay}.

\clearpage
\section{Lattice attention heatmaps without ALiBi}
\label{sec:appendix-lattice-attention-heatmaps-no-alibi}
\begin{figure}[htbp]
    \centering
    \includegraphics[width=0.9\linewidth]{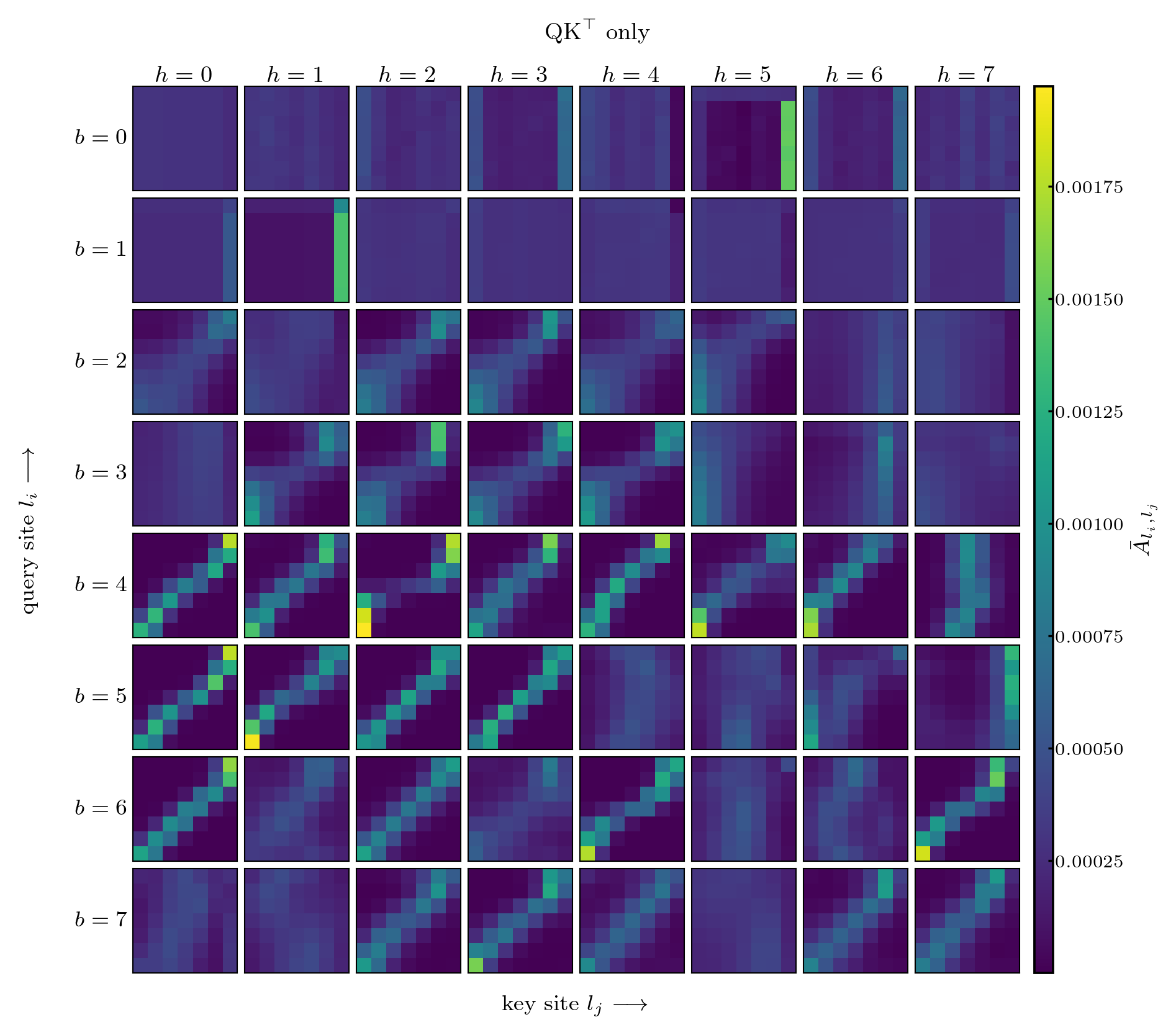}
    \caption{Spatial attention $\langle\bar{A}_{l_i,l_j}^{(\ell,h)}\rangle$ with ALiBi omitted during evaluation, for all blocks and heads of the model trained on $L=3$--$7$. Axes and averaging match Fig.~\ref{fig:attention-heatmap-alibi}: 20 trajectories with $L=7$, one defect site, and $C_6=1.2\times10^5\,\mathrm{MHz}\,\mu\mathrm{m}^6$.}
    \label{fig:attention-heatmap-no-alibi}
\end{figure}

Fig.~\ref{fig:attention-heatmap-no-alibi} uses the same trained model and trajectories as Fig.~\ref{fig:attention-heatmap-alibi}, but omits the ALiBi term from the scores before the softmax during evaluation. The queries, keys, and temporal RoPE are unchanged, and we apply the same averaging procedure [Eqs.~\eqref{eq:attention-time-integrate-out} and~\eqref{eq:attention-time-integrate-out-trajectory-average}]. The early blocks are nearly uniform. In the middle and late blocks, diagonal bands largely persist in the same heads, indicating that the query--key products also contribute to the spatial structure.

\clearpage
\section{Dependence of blockade leakage on defect position}
\label{sec:appendix-leakage-sites}
\begin{figure}[htbp]
    \centering
    \includegraphics[width=0.96\linewidth]{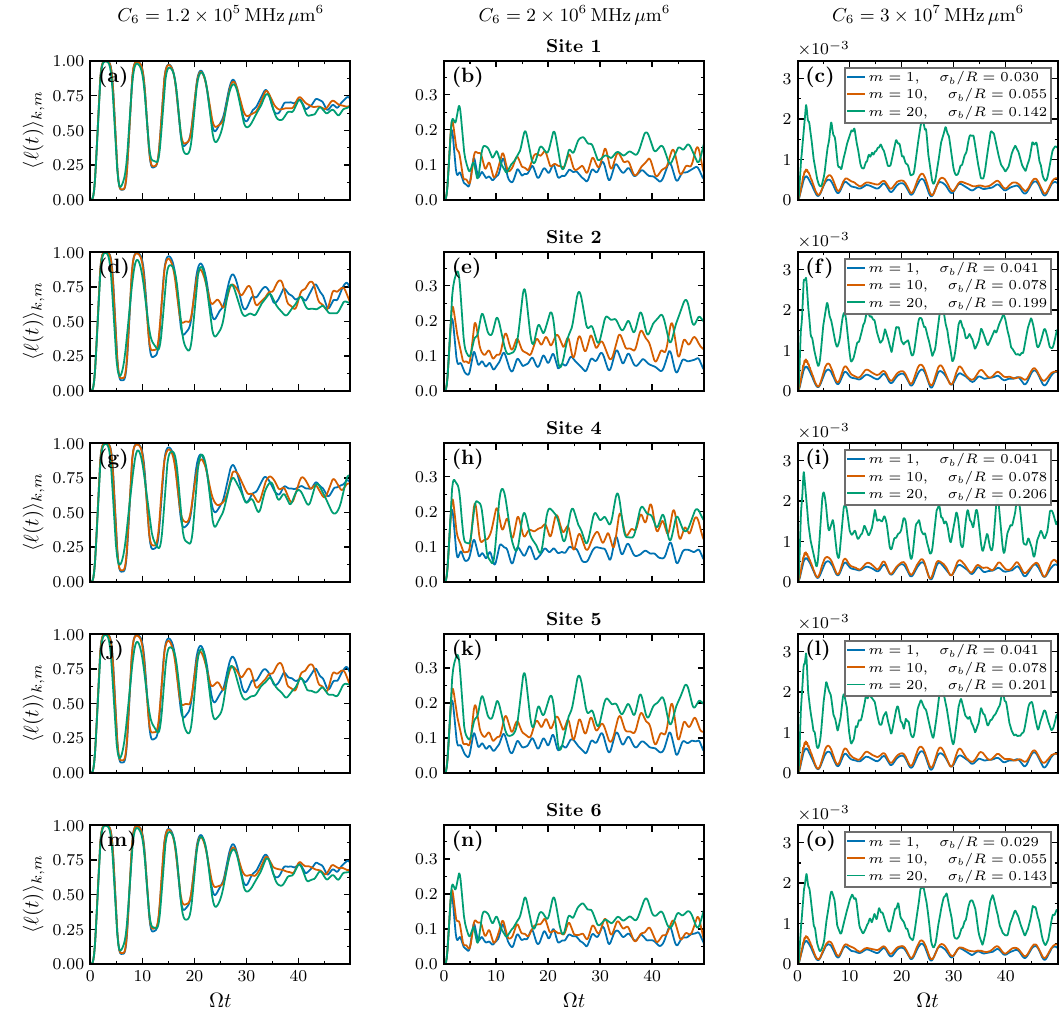}
    \caption{Ensemble-mean blockade leakage at the remaining defect sites of an $L=6$ chain, complementing the third-site example in Fig.~\ref{fig:mean-leakage}. Rows show sites 1, 2, 4, 5, and 6, numbered from left to right; columns show $C_6=1.2\times10^5$, $2\times10^6$, and $3\times10^7\,\mathrm{MHz}\,\mu\mathrm{m}^6$. Blue, orange, and green curves denote bins $m=1$, $10$, and $20$, with site-specific root-mean-square bond deviations $\sigma_b/R$ in each row's legend. Each curve averages 100 geometries, reused across interaction strengths for each site and bin. The initial state is $|\mathbf{0}\rangle$, with $R=8\,\mu\mathrm{m}$, $\Omega=2.5\,\mathrm{MHz}$, and zero detuning. Axis limits are shared within each column; the rightmost column uses a $10^{-3}$ vertical-axis multiplier. All five sites show appreciable leakage at weak interactions and strong suppression at the largest $C_6$, with visible distortion dependence at intermediate interactions.}
    \label{fig:leakage-remaining-sites}
\end{figure}

Fig.~\ref{fig:leakage-remaining-sites} extends the third-site example to the other five sites. All show appreciable, oscillatory leakage at weak $C_6$, smaller but distortion-dependent leakage at intermediate $C_6$, and strong suppression at the largest $C_6$. The detailed oscillations vary with the displaced site, while the overall interaction dependence is similar.

\clearpage
\section{Trajectory-averaged attention with ALiBi for all blocks and heads}
\label{sec:traj-averaged-attention-alibi-all-blocks-all-heads}
\begin{figure}[htbp]
    \centering
    \includegraphics[width=0.62\linewidth]{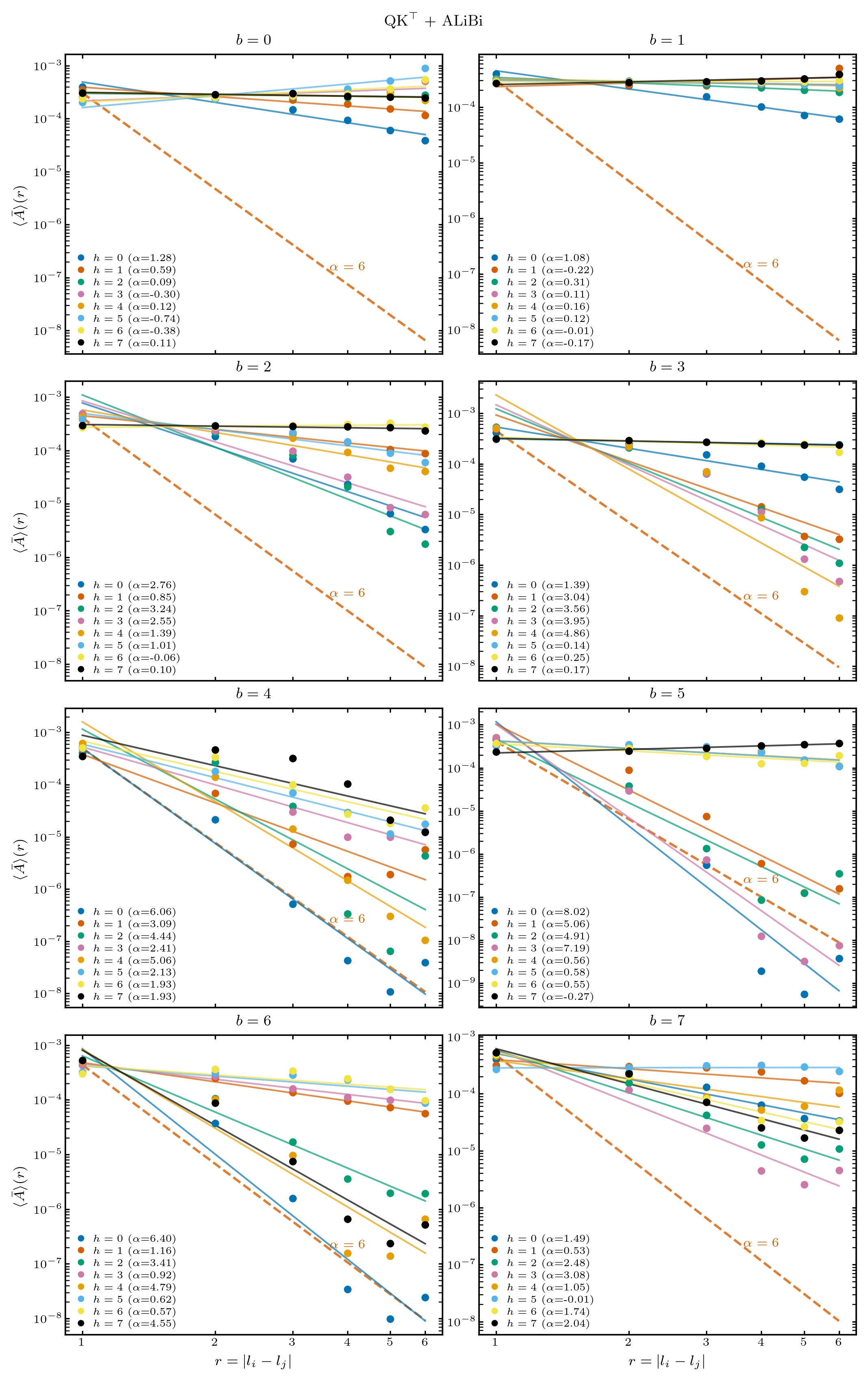}
    \caption{Distance dependence of spatial attention with ALiBi for all blocks of the model trained on $L=3$--$7$. Points show $\langle\bar{A}\rangle(r)$, colors denote heads, and solid lines are fits proportional to $r^{-\alpha}$. Dashed lines indicate $r^{-6}$. Weights are averaged over 20 trajectories with $L=7$, one defect site, and $C_6=1.2\times10^5\,\mathrm{MHz}\,\mu\mathrm{m}^6$.}
    \label{fig:attention-power-law-decay-full-alibi}
\end{figure}

Fig.~\ref{fig:attention-power-law-decay-full-alibi} shows the distance dependence obtained by reducing the matrices in Fig.~\ref{fig:attention-heatmap-alibi} according to Eq.~\eqref{eq:attention-reduced} and fitting Eq.~\eqref{eq:attention-scale}. Most heads in the early blocks are nearly flat, consistent with Appendix~\ref{sec:appendix-lattice-attention-heatmaps-alibi}. Weak decay appears in block 2, while blocks 4--6 exhibit the strongest distance dependence. Head 0 in block 4 gives $\alpha=6.06$, and block 7 is again closer to uniform.

\clearpage
\section{Trajectory-averaged attention without ALiBi for all blocks and heads}
\label{sec:traj-averaged-attention-no-alibi-all-blocks-all-heads}
\begin{figure}[htbp]
    \centering
    \includegraphics[width=0.62\linewidth]{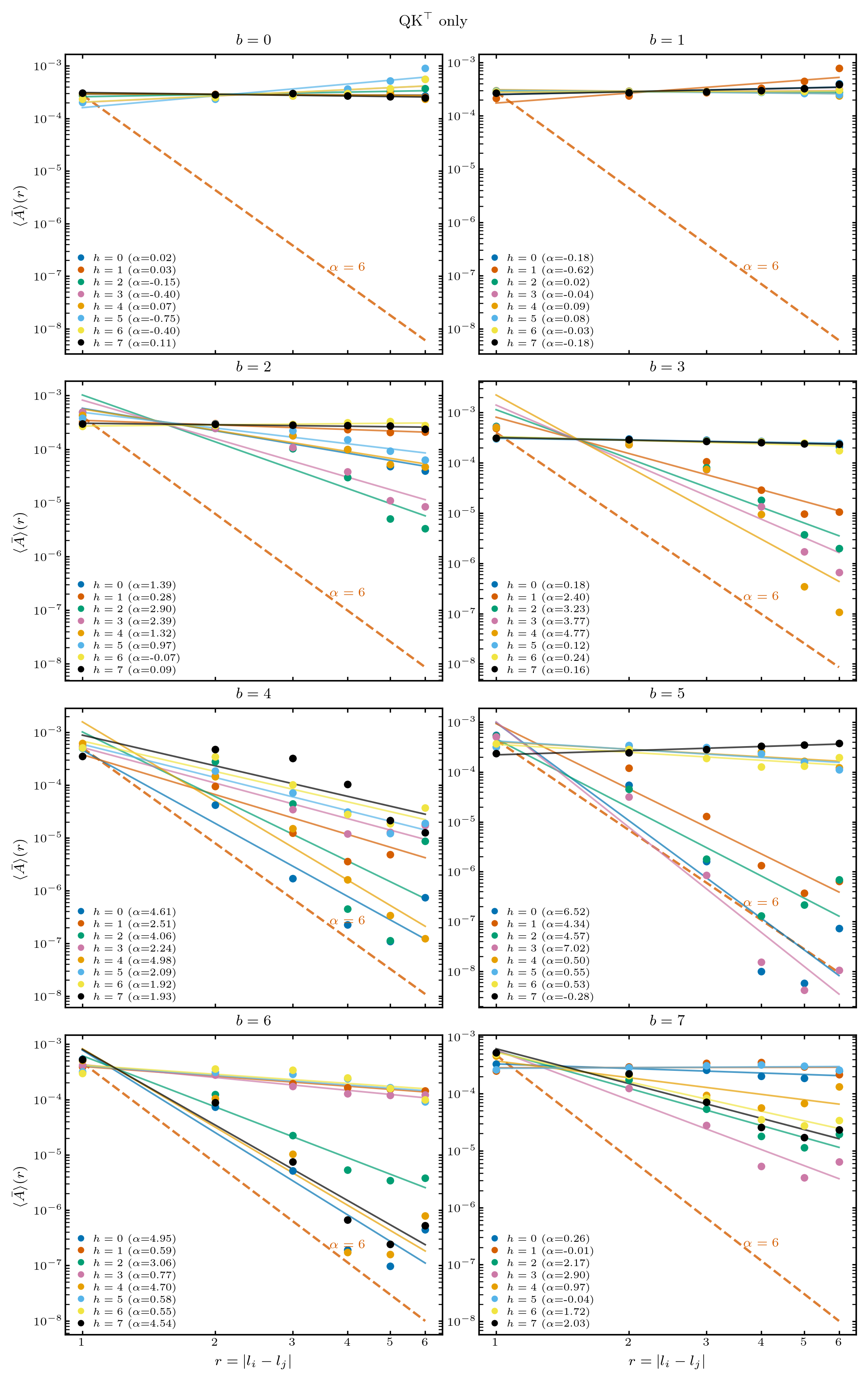}
    \caption{Distance dependence of spatial attention with ALiBi omitted during evaluation, for all blocks of the model trained on $L=3$--$7$. Points, colors, and fit lines follow Fig.~\ref{fig:attention-power-law-decay-full-alibi}. Weights are averaged over the same 20 trajectories with $L=7$, one defect site, and $C_6=1.2\times10^5\,\mathrm{MHz}\,\mu\mathrm{m}^6$.}
    \label{fig:attention-power-law-decay-no-alibi}
\end{figure}

Following Appendix~\ref{sec:traj-averaged-attention-alibi-all-blocks-all-heads}, Fig.~\ref{fig:attention-power-law-decay-no-alibi} shows $\langle\bar{A}^{(\ell,h)}\rangle(r)$ with ALiBi omitted from the attention scores during evaluation. Removing the bias generally weakens the distance decay, most visibly in low-index heads. For example, head 0 of block 4 gives $\alpha=4.61$, compared with $6.06$ when ALiBi is retained.

\clearpage
\section{DiT training procedures}
\label{sec:appendix-dit-training-procedures}
Algorithm~\ref{alg:dit_training} summarizes the DiT training procedure. Padded sites are masked in attention and padded bonds are excluded from the loss. Here $T_{\rm phys}=T=2000$, and $L$ denotes the maximum chain length in a batch; masks select each record's physical sites and bonds. Training uses a total batch size of 48 across two GPUs and bfloat16 mixed precision. The pseudocode uses the implementation's zero-based diffusion indices, so its schedule entry $\bar{\alpha}_t$ corresponds to $\bar{\alpha}_{t+1}$ in the main text.
\begin{algorithm}[H]
\caption{Training a conditional diffusion transformer for bond inference}
\label{alg:dit_training}
\begin{algorithmic}[1]
\Require Dataset $\mathcal{D}$ of training records and target bonds, number of epochs $E=100$, diffusion steps $N_d=1000$, normalization parameters $\mu_b,s_b$
\State Initialize hybrid RoPE--ALiBi DiT $\mathcal{M}$ with $T=2000$, embedding dimension $256$,
\Statex \hspace{\algorithmicindent}8 blocks, 8 heads, and convolutional kernel and stride $(4,1)$
\State Initialize AdamW optimizer with learning rate $\eta=3\times10^{-4}$ and cosine decay over $E$ epochs
\State Initialize Gaussian diffusion process $\mathcal{Q}$
\For{epoch $=1$ to $E$}
    \State $\text{epoch\_loss} \gets 0$, $\text{num\_batches} \gets 0$
    \For{each batch in $\text{DataLoader}(\mathcal{D})$}
        \State $\mathbf{dynamics} \gets \text{batch}[\text{``dynamics''}]$ \Comment{shape $(B,T_{\rm phys},1,L)$}
        \State $\mathbf{bonds\_clean} \gets \text{batch}[\text{``bonds''}]$ \Comment{shape $(B,L)$}
        \State Obtain masks for physical sites and bonds; $C_6$ is dataset metadata, not a model input
        \State $L \gets \mathbf{dynamics}.\text{shape}[-1]$
        \State Sample stored diffusion index $\mathbf{t} \sim \mathcal{U}\{0,\dots,N_d-1\}^{B}$
        \State $\mathbf{bonds\_norm}\gets(\mathbf{bonds\_clean}-\mu_b)/s_b$
        \State $\mathbf{bonds\_noisy},\,\boldsymbol{\varepsilon}_{\rm gt} \gets \mathcal{Q}.\text{q\_sample}(\mathbf{bonds\_norm},\,\mathbf{t})$
        \State Set padded bond entries to zero using the physical-bond mask
        \State $\mathbf{bonds\_noisy} \gets \text{broadcast}(\mathbf{bonds\_noisy}, (B,T_{\rm phys},L))$ \Comment{repeat across time axis}
        \State Construct two-channel input
        \State $\mathbf{X} \gets \text{cat}\bigl(\mathbf{bonds\_noisy}.\text{unsqueeze}(2),\,\mathbf{dynamics}\bigr) \in \mathbb{R}^{B \times T_{\rm phys} \times 2 \times L}$
        \State $\mathbf{pred} \gets \mathcal{M}(\mathbf{X},\,\mathbf{t},\,\text{site\_mask})$ \Comment{shape $(B,1,T_{\rm phys},L)$}
        \State Extract the bond-noise prediction at the first physical-time index
        \State $\boldsymbol{\varepsilon}_{\rm pred} \gets \mathbf{pred}[:,0,0,:]$
        \State Compute noise-prediction loss
        \State $\mathcal{L} \gets \text{MSE}(\boldsymbol{\varepsilon}_{\rm pred},\,\boldsymbol{\varepsilon}_{\rm gt})$ over physical bonds only
        \State $\mathcal{L}.\text{backward}()$
        \State Clip the gradient norm at 1, update model parameters, and reset the gradients
        \State $\text{epoch\_loss} \gets \text{epoch\_loss} + \mathcal{L}.\text{item}()$
        \State $\text{num\_batches} \gets \text{num\_batches} + 1$
    \EndFor
    \State $\text{avg\_loss} \gets \text{epoch\_loss} / \text{num\_batches}$
    \State Log $\text{avg\_loss}$ for the epoch
    \State Advance the cosine learning-rate schedule
\EndFor
\State Save the trained model parameters
\end{algorithmic}
\end{algorithm}

\clearpage
\section{DiT sampling procedure}
\label{sec:appendix-dit-sampling}
Algorithm~\ref{alg:dit_sampling} summarizes bond inference using DDIM sampling. As in Algorithm~\ref{alg:dit_training}, indices are zero-based: the final stored index 0 is the first noisy schedule entry, not the ideal clean endpoint. All sites in the single input chain are valid, so the site mask is implicit.
\begin{algorithm}[H]
\caption{DDIM sampling for bond inference}
\label{alg:dit_sampling}
\begin{algorithmic}[1]
\Require Trained model \(\mathcal{M}\), diffusion schedule \(\mathcal{Q}\), observed dynamics \(\mathbf{dynamics} \in \mathbb{R}^{1 \times T_{\rm phys} \times 1 \times L}\), number of samples \(N=50\), DDIM steps \(S=20\), normalization parameters $\mu_b,s_b$
\For{\(n=1\) to \(N\)}
    \State \(\mathbf{x} \gets \text{randn}(L-1)\) \Comment{initial noise for the physical bonds}
    \State \(\text{indices} \gets \text{linspace}(999,0,S+1)\)
    \For{\(i = 0\) to \(S-1\)}
        \State \(\mathbf{t} \gets \text{full}((1,), \text{indices}[i],\; \text{device},\; \text{long})\)
        \State \(\mathbf{t}_{\rm next} \gets \text{full}((1,), \text{indices}[i+1],\; \text{device},\; \text{long})\)
        \State \(\mathbf{b}_{\rm noisy} \gets \text{broadcast}(\mathbf{x}, (1,T_{\rm phys},L-1))\)
        \State \(\mathbf{b}_{\rm noisy\_padded} \gets \text{pad}(\mathbf{b}_{\rm noisy}, (0,1), \text{value}=0)\) \Comment{to length \(L\)}
        \State Construct input
        \State \(\mathbf{X} \gets \text{cat}\bigl(\mathbf{b}_{\rm noisy\_padded}.\text{unsqueeze}(2),\,\mathbf{dynamics}\bigr) \in \mathbb{R}^{1 \times T_{\rm phys} \times 2 \times L}\)
        \State \(\mathbf{pred}\gets\mathcal{M}(\mathbf{X},\mathbf{t})\) \Comment{shape $(1,1,T_{\rm phys},L)$}
        \State \(\boldsymbol{\varepsilon}_\mathrm{pred} \gets \mathbf{pred}[0,0,0,:L-1]\)
        \State Apply the deterministic DDIM update
        \State \(\displaystyle \hat{\mathbf{x}}_0 \gets \frac{\mathbf{x} - \sqrt{1-\bar{\alpha}_t}\,\boldsymbol{\varepsilon}_\mathrm{pred}}{\sqrt{\bar{\alpha}_t}}\)
        \State \(\displaystyle \mathbf{x} \gets \sqrt{\bar{\alpha}_{t_{\rm next}}}\,\hat{\mathbf{x}}_0 + \sqrt{1-\bar{\alpha}_{t_{\rm next}}}\,\boldsymbol{\varepsilon}_\mathrm{pred}\)
    \EndFor
    \State Store \(s_b\mathbf{x}+\mu_b\) in sample buffer \Comment{physical bond lengths}
\EndFor
\State \Return \(\text{mean}(\text{samples}),\ \text{std}(\text{samples})\) \Comment{over \(N\) denoising samples}
\end{algorithmic}
\end{algorithm}
\twocolumngrid

\end{document}